\documentclass[10pt,conference]{IEEEtran}
\IEEEoverridecommandlockouts

\usepackage{cite}
\usepackage[most]{tcolorbox}
\newtcolorbox{rqanswerbox}{
  colback=gray!5,
  colframe=black!40,
  boxrule=0.4pt,
  arc=1pt,
  left=3pt,
  right=3pt,
  top=3pt,
  bottom=3pt,
  before skip=0.75em,
  after skip=0.75em
}
\newcommand{\rqanswer}[2]{%
\begin{rqanswerbox}
\noindent\textbf{#1.} #2
\end{rqanswerbox}
}
\newcommand{\redx}[1]{\textcolor{black}{#1}}
\newcommand{\bluex}[1]{\textcolor{black}{#1}}
\newcommand{\greenx}[1]{\textcolor{black}{#1}}
\usepackage{multirow}
\usepackage[caption=false,font=footnotesize]{subfig}
\usepackage{placeins}
\usepackage{amsmath,amssymb,amsfonts}
\usepackage{algorithmic}
\usepackage{graphicx}
\usepackage{textcomp}
\usepackage{xcolor}
\usepackage{float}
\usepackage{url}
\usepackage{booktabs}
\usepackage[hidelinks]{hyperref}
\usepackage{xurl}
\usepackage{enumitem}
\def\BibTeX{{\rm B\kern-.05em{\sc i\kern-.025em b}\kern-.08em
    T\kern-.1667em\lower.7ex\hbox{E}\kern-.125emX}}

\begin{document}

\title{Merged, but Maintained? Refactoring and Code Quality in Agent-Authored Pull Requests}

\author{
\IEEEauthorblockN{
Razvan Mihai Popescu,
Inaesh Joshi,
Maliheh Izadi
}
\IEEEauthorblockA{
Delft University of Technology, The Netherlands\\
R.M.Popescu@tudelft.nl, 
I.Joshi-2@student.tudelft.nl, 
M.Izadi@tudelft.nl
}
}

\maketitle

\begin{abstract}

\redx{Autonomous coding agents can now submit pull requests to open-source repositories, raising questions about the quality of the code they produce.}
In this work, we collect approximately 5 million GitHub pull requests authored by coding agents and humans and study refactoring behavior and maintainability-related signals. 
Our dataset covers ten agents, four programming languages, and repositories with varying popularity and domains. 
From this dataset, we analyze a stratified sample of 321,986 merged PRs~\bluex{from humans and six high-activity agents} using refactoring detectors, code-smell tools, 
static maintainability metrics, and two months of post-merge file evolution.
We find that \bluex{agents typically} refactor less frequently and with lower diversity than \bluex{humans},
but their refactorings tend to affect larger code regions. \bluex{Merged agent-authored PRs} also show a higher 
prevalence of code smells, although median changes in most static maintainability metrics are minimal. 
Repository context matters: language and repository popularity show clearer differences than domain alone. 
Post-merge, agent-introduced refactorings are generally retained at rates comparable to human-authored refactorings, 
but files touched by agents receive more follow-up commits and show greater early volatility in some indicators.
\bluex{Overall, our findings suggest that agent and human PRs differ more in refactoring behavior than in maintainability-related measures, pointing to refactoring scope, smell changes, and follow-up activity as the main cues for reviewing agent contributions.}

\end{abstract}


\section{Introduction}
\label{chapter:introduction}

\redx{In recent years, large language models (LLMs) have become a key driver of progress across domains, including software engineering (SE).}
Traditional coding practices have gradually changed with the arrival of LLM-based assistants, which were capable of completing entire lines of~\mbox{code~\cite{IntelliCodecompose, code4me}.} \bluex{Given} their reactive nature, these systems lacked any notion of autonomy and long-horizon reasoning, with developers retaining full governance throughout the development~\mbox{process~\cite{ barke_2023_groundedcopilot, hassan_2024_ainativesoftwareengineeringse}.} 
\redx{SE has since become \bluex{AI-native}, with human-AI collaboration driven by intent and conversation~\cite{hassan_2024_ainativesoftwareengineeringse}, enabled by autonomous coding agents (ACAs) that interpret high-level intent, plan multi-step changes, and run tools with minimal human intervention~\cite{borg_2025_echoesaiinvestigatingdownstream, survey_agents}.}
In open-source software (OSS) platforms such as GitHub, agentic activity is now measurable at scale~\cite{aitw_2025_dashboard, li_2025_riseaiteammatessoftware, perils_msr2026}, while recent adoption trends suggest that nearly 80\% of new developers on GitHub in 2025 use Copilot within their first week~\cite{github_octoverse_2025_typescript}. As these agents are now capable of operating version control systems by opening pull requests (PRs), committing changes, and reviewing code, OSS provides an in-the-wild environment for observation, bringing assessment closer to real-world practices and moving away from the constraints of static benchmarks and user studies~\cite{popescu_2026_InvestigatingAutonomousAgent}.

The growing use of ACAs highlights the need for timely evaluations that go beyond artifact correctness and consider practical software qualities such as~\mbox{code maintainability.} While maintainability itself is a broad term, we characterize it as \bluex{the degree to which software can be} understood, modified, and extended with reasonable effort~\cite{ieee_1990_se_glossary, riaz_2009_SystematicReviewSoftware}. Refactoring, the task of restructuring code without changing its observable behavior, is therefore an integral practice for maintaining software 
and limiting technical debt~\cite{fowler_2018_refactoring}.

\redx{Recent studies suggest that coding agents are widely adopted in OSS, with their PRs merged quickly after creation~\cite{li_2025_riseaiteammatessoftware, watanabe_2025_useagenticcodingempirical, popescu_2026_InvestigatingAutonomousAgent},
yet less is known about the quality of these contributions.}
\redx{Initial evidence from Java PRs shows that refactoring has become a substantial part of agent activity: 26.1\% of agent commits explicitly involve
refactoring, while 53.9\% of their refactorings lack stated intent~\cite{horikawa_2025_agenticrefactoringempiricalstudy}. Although they do not consistently degrade code quality, 
agents perform fewer architectural refactorings than humans and mostly report maintainability as their motivation~\cite{ottenhof_2026_HowAgentsRefactor, horikawa_2025_agenticrefactoringempiricalstudy}.
Agent-authored code also exhibits higher churn and lower survival rates than human-authored code, but the analysis covers only 
short observation windows and does not assess broader maintainability implications~\cite{popescu_2026_InvestigatingAutonomousAgent}.}
Despite these findings, prior research has focused on a narrow set of agents, programming languages, or highly starred repositories, \redx{often from the same dataset~\cite{li_2026_AIDev}}, offering only a partial view of the agentic landscape in OSS~\cite{li_2025_riseaiteammatessoftware, horikawa_2025_agenticrefactoringempiricalstudy, ottenhof_2026_HowAgentsRefactor, cynthia_2026_BugFixesEmpirical}. \redx{Moreover, how agent contributions reshape code and its maintainability across repository contexts, and whether these changes persist after merge, \bluex{remain} underexplored~\cite{popescu_2026_InvestigatingAutonomousAgent, horikawa_2025_agenticrefactoringempiricalstudy, ottenhof_2026_HowAgentsRefactor}.}

We build on these insights and conduct a large-scale empirical evaluation of agent- and human-authored PRs in OSS, with particular emphasis on refactoring and maintainability. To our knowledge, we construct the largest dataset of agent- and human-authored PRs with associated metadata, covering 10 ACAs and human contributors across C++, Java, JavaScript, and Python. We investigate refactoring activity and maintainability across programming languages, repository popularity, and application domains, and trace post-merge evolution to examine whether observed effects persist or evolve.   

\redx{Our results show that \bluex{most agents} refactor less often and with lower diversity than humans, but their refactorings tend to cover larger code regions. \bluex{Merged agent PRs} also show a higher prevalence of smells, but their merge-time \bluex{changes in static metrics} differ only marginally from those of humans. Refactoring differences are most pronounced in Python, Java, and 
low- and medium-popularity repositories, while domain plays a smaller role. After merge, agent refactorings are retained at 
rates similar to human ones, but agent-touched files receive more follow-up commits and fluctuate more early on in some metrics.
Together, these results point to a distinct change profile for agent contributions, with fewer but larger refactorings and more 
post-merge activity, but without consistently worse \bluex{maintainability outcomes}.}

The contributions of this study are as follows:
\begin{itemize}
    \item We construct a large-scale GitHub dataset of ten agents and four programming languages, totaling 4,910,698 PRs. 

    \item We examine agent- and human-authored PRs in terms of refactoring activity and quality metrics, including code smells, cyclomatic complexity, line duplication density, Halstead volume, fan-out, and maintainability index.

    \item We analyze how repository characteristics, including programming language, repository popularity, and domain, shape refactoring and maintainability-related indicators.

    \item We conduct a longitudinal post-merge analysis, tracking refactoring persistence and post-merge evolution of maintainability-related signals.

    \item The dataset and source code will be made publicly available upon publication.

\end{itemize}

\section{Related Work}
\label{chapter:related-work}

\subsection{From Language Models to Agentic Systems}

LLMs have been applied throughout the software engineering lifecycle, supporting tasks such as code completion, 
translation, review, documentation, and test generation~\cite{belzner_2023_llmassistedse, chen_2025_surveyevaluatinglargelanguagecodegen, vaithilingam_2022_expectationvsexperience, pan_2024_lostintranslation, fan_2023_largelanguagemodelssoftware, macke_2024_testingeffectcodedocumentation}, 
with growing evidence of productivity gains for developers~\cite{peng_2023_impactaideveloperproductivity, ziegler_2024_copilotproductivity, paradis_2024_doesaiimpactdevelopment, weisz_2025_examininguseimpactai}. 
Early assistants such as Code4Me~\cite{code4me}, GitHub Copilot~\cite{copilotempirical}, and AIBugHunter~\cite{aibughunter} were able to predict lines of code, 
translate comments into code, or detect vulnerabilities, but their limited context and reasoning still kept developers 
responsible for planning, integration, and validation.

As LLMs improved at following instructions and reasoning over longer contexts, 
they became the foundation of agentic systems, marking a shift from SE 1.0 to 
AI-native SE 3.0~\cite{li_2025_riseaiteammatessoftware, hassan_2024_ainativesoftwareengineeringse}. 
Agents can now plan and decompose tasks, use external tools, and iteratively modify, execute, test, 
and debug code~\cite{survey_agents, li_2025_riseaiteammatessoftware}. As a result, ACAs such as SWE-Agent~\cite{swe-agent} 
and RepairAgent~\cite{repairagent} have shown strong performance on issue resolution and bug fixing, while multi-agent 
systems such as CodeAgent~\cite{zhang-etal-2024-codeagent} and MaintainCoder~\cite{wang2025maintaincodermaintainablecodegeneration} 
extend this paradigm through coordination and role specialization.

\begin{figure*}[t]
    \centering
    \includegraphics[
        width=0.80\textwidth,
        trim=0 625 0 0,
        clip
    ]{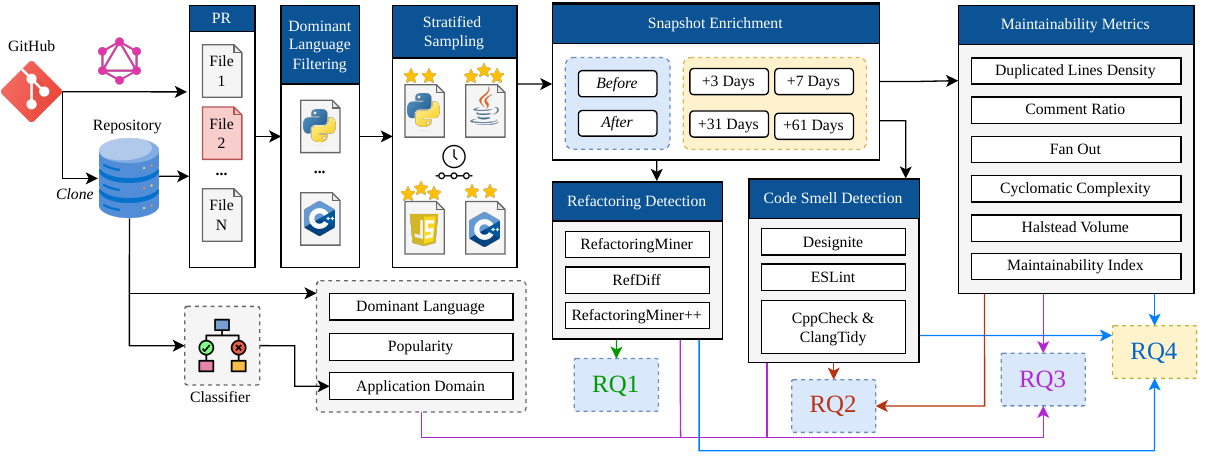}
    \caption{Overview of the enrichment and code analysis pipeline. For each PR, the repository is cloned, dominant-language files are extracted, and \textit{before}, \textit{after}, and longitudinal snapshots are constructed. Repository metadata supports topic classification, while language-specific tools compute metrics.}
    \label{fig:enrichment-and-analysis}
\end{figure*}

\subsection{Autonomous Coding Agents in Open-Source Software}
\label{chapter:related-work-subsec:acas-in-practice}

The practical relevance of ACAs is reflected in their transition from prototypes to mass-adopted products. Between May 2025 and May 2026, popular ACAs assisted in opening approximately 6 million GitHub PRs \cite{aitw_2025_dashboard}. 
Along with this growth, many benchmarks, including SWE-Bench~\cite{jimenez2024swebenchlanguagemodelsresolve}, ProjDevBench~\cite{lu_2026_projdevbenchbenchmarkingaicoding}\bluex{,} and TerminalBench~\cite{merrill2026terminalbenchbenchmarkingagentshard}, 
have been proposed to evaluate coding agents on multi-step SE tasks inspired by real-world practice. 
However, their static, controlled settings focus on short-term functional correctness, overlooking maintainability, comparisons with human-authored code, repository context, and post-integration evolution.

Recent empirical work brings agent evaluation closer to practice by analyzing ACA contributions in the wild. Using a subset of the AIDev dataset~\cite{li_2026_AIDev} covering repositories with over 500 stars and agents such as Codex, Claude Code, Copilot, Cursor, and Devin, the authors report high adoption of ACAs in OSS, with PRs that span various tasks, including bug fixing and feature implementation, and are submitted substantially faster than those of human developers~\cite{li_2025_riseaiteammatessoftware}. However, ACA-authored PRs are merged less frequently, suggesting that faster development and broader adoption do not necessarily translate into~\mbox{higher-quality contributions}.

Another study of 567 Claude Code PRs across 157 OSS projects finds that ACAs are frequently used for non-functional tasks, including refactoring, documentation, and testing~\cite{watanabe_2025_useagenticcodingempirical}. Although most agent-attributed PRs are eventually merged, many require human revision, particularly for bug fixes, documentation, and adherence to project conventions.

Beyond merge outcomes, previous work analyzed approximately 110,000 PRs from five agents to characterize contribution activity and early post-merge evolution~\cite{popescu_2026_InvestigatingAutonomousAgent}. The authors found that agents predominantly modify TypeScript files, introduce more lines of code per PR, and contribute more often to lower-starred repositories, where their PRs receive fewer comments and reviews despite being merged faster than human-authored PRs. Their post-merge analysis, limited to three weeks, further suggests higher churn and lower survivability for agent-authored code~\cite{popescu_2026_InvestigatingAutonomousAgent}.

Collectively, these studies suggest that ACAs are becoming more common, with OSS serving as a valuable setting for analyzing their behavior at scale. However, they mostly focus on adoption, merge behavior, and interaction signals, leaving open questions about how agent-authored contributions affect refactoring and maintainability over time.

\subsection{Agent-Driven Refactoring and Code Quality}
\label{chapter:related-work-subsec:agent-refactoring}

A second line of work has explored refactoring and code quality. Using 12,256 Java OSS PRs from AIDev, the authors identified 15,451 refactoring operations and found that 26.1\% of agent-authored commits explicitly perform refactoring~\cite{horikawa_2025_agenticrefactoringempiricalstudy}. Compared with humans, ACAs perform fewer high-level but more low-level refactorings, mostly localized changes such as variable renaming and type modifications.

Similarly, another study compares Java refactoring operations (RefOps) from five agents with human RefOps across 86 projects in AIDev~\cite{ottenhof_2026_HowAgentsRefactor}. Using RefactoringMiner and DesigniteJava, they find that agentic RefOps are concentrated in annotation-related changes, whereas human RefOps are more structurally diverse. Their code smell analysis suggests that ACAs do not consistently degrade quality, although Cursor exhibits a significant increase in smells~\cite{ottenhof_2026_HowAgentsRefactor}. Lastly, another work analyzes 1,210 merged bug-fix PRs across 206 Python repositories from AIDev, finding that newly introduced code-quality issues are largely explained by code churn, while code smells remain the dominant issue at merge time~\cite{cynthia_2026_BugFixesEmpirical}.

Overall, these studies rely on small subsets of the same dataset, limited to a single language, while overlooking the post-merge evolution of agent- and human-authored contributions. We extend these works by considering multiple programming languages, repository characteristics, and the post-merge evolution of refactoring and maintainability across multiple code quality indicators at scale.

\begin{table}[t]
\centering
\caption{Signals used to identify agent-authored PRs.}
\label{tab:agent-signals}
\footnotesize
\renewcommand{\arraystretch}{1.15}
\begin{tabular}{p{0.25\columnwidth}p{0.65\columnwidth}}
\toprule
\textbf{Agent} & \textbf{Identification Signals} \\
\midrule

\textbf{Amazon Q} & author: amazon-q-developer[bot], head: Q-DEV \\
\textbf{Claude Code} & author: claude[bot], head: claude/, (``Co-Authored-By: Claude'' OR ``Generated with Claude Code'') \\
\textbf{Cline} & (``Reviewed by Cline'' OR ``Generated by Cline'' OR ``cline.bot'') \\
\textbf{Codegen} & author: codegen-sh, (``About Codegen'') \\
\textbf{Cosine} & head: cosine/ \\
\textbf{Cursor} & head: cursor/ \\
\textbf{Devin} & author: devin-ai-integration[bot], head: devin/ \\
\textbf{GitHub Copilot} & head: copilot/ \\
\textbf{Google Jules} & author: google-labs-jules[bot] \\
\textbf{JetBrains Junie} & author: jetbrains-junie[bot] OR junie-eap[bot] \\
\textbf{OpenAI Codex} & head: codex/ \\
\textbf{OpenHands} & author: openhands OR openhands-agent, head: openhands, (``Co-authored-by: openhands'' OR ``Automatic fix generated by OpenHands'') \\
\textbf{Open SWE} & head: open-swe/ \\
\textbf{Tembo} & author: tembo-io, head: tembo/ \\

\bottomrule
\end{tabular}
\end{table}

\section{Methodology}
\label{chapter:method}

\subsection{Research Questions}
\label{chapter:introduction:research-questions}

We answer the following research questions (RQs), using the methodology presented in Figure~\ref{fig:enrichment-and-analysis}:

\begin{enumerate}[label=\textbf{RQ\arabic*}]
    \item How do agent- and human-authored PRs differ in the frequency, type, and scope of refactorings?

    \item What are the differences in maintainability outcomes between agent- and human-authored PRs?
    
    \item To what extent do repository characteristics relate to refactoring behavior and maintainability effects in agent-assisted development?

    \item How do agent-authored contributions evolve after a merge in terms of refactoring activity and maintainability?

\end{enumerate}

\subsection{Data Extraction}
\label{method:data-extraction}
We scrape PRs with corresponding repository, commit, user, and file-related metadata over an eight-month period (May -- December 2025), using the GraphQL search endpoint and REST API (dataset schema in replication package). We target 10 ACAs: Claude Code~\cite{anthropic_2025_claude_code}, CodeGen~\cite{codegen_2025_codegen}, Codex~\cite{openai_2025_introducing_codex}, Copilot~\cite{github_2025_copilot},
Cosine~\cite{cosine_2026_cosine}, Cursor~\cite{cursor_2025_aiide}, Devin~\cite{devin_2024_ai_software_engineer}, Jules~\cite{google_2025_introducingjules}, Junie~\cite{jetbrains_2025_junie}\bluex{,} and OpenHands~\cite{wang_2025_openhands}. 

\redx{Agent-authored PRs are identified through explicit authorship signals, while human-authored PRs exclude bot and agentic contributions (GitHub author type \texttt{Bot}, logins ending in \texttt{[bot]}, and known ACA signals), following previous work on authorship attribution~\cite{popescu_2026_InvestigatingAutonomousAgent, li_2025_riseaiteammatessoftware, perils_msr2026}.} 

These signals include PR author identities, head branch-name patterns, and attribution markers in the PR body, as~\mbox{shown in Table~\ref{tab:agent-signals}.} 

\bluex{Due to low activity, signals from~\mbox{Amazon Q,} Cline, \bluex{Open SWE}, and Tembo were used only to filter the human cohort.}

\redx{We adopt the time-windowed scraping procedure of prior work for collecting the agent and human cohorts~\cite{popescu_2026_InvestigatingAutonomousAgent}, spreading PRs across the full period to reduce the influence of any temporal activity spikes.}

Due to potential repository renames or transfers, we deduplicate our data using the PR ID and base repository ID, accounting for 0.33\% of cases. 
Additionally, two authors independently validated~\redx{the authorship} of a random sample of 200 instances\redx{, evenly split across cohorts} (Cohen's $\kappa = 0.81$), with conflicts resolved by a third author. Ultimately, we identify 517,880 human-authored PRs and 4,392,818 agent-authored PRs across 863,819 repositories.

\begin{table*}[t]
\centering
\caption{Candidate and sampled PRs by analyzed cohort. Dominant language and repo popularity are computed over the sampled PRs.}
\label{tab:analyzed-dataset}
\scriptsize
\setlength{\tabcolsep}{2.7pt}
\begin{tabular}{lrrrrrrrrrrrr}
\toprule
\multirow{2}{*}{\textbf{Cohort}} &
\multirow{2}{*}{\textbf{Candidate PRs}} &
\multirow{2}{*}{\textbf{Candidate Repos}} &
\multirow{2}{*}{\textbf{Sampled PRs}} &
\multirow{2}{*}{\textbf{Sampled Repos}} &
\multirow{2}{*}{\textbf{Longitudinal PRs}} &
\multicolumn{4}{c}{\textbf{Dominant Language}} &
\multicolumn{3}{c}{\textbf{Repo Popularity}} \\
\cmidrule(lr){7-10} \cmidrule(lr){11-13}
& & & & & &
\textbf{C++} & \textbf{Java} & \textbf{JavaScript} & \textbf{Python}
& \textbf{Low} & \textbf{Medium} & \textbf{High} \\
\midrule
Humans  & 517,880   & 314,654 & 51,875 & 38,278 & 5,172 & 13,888 & 12,815 & 12,496 & 12,676 & 24,602 & 12,493 & 14,780 \\
Codex   & 2,509,669 & 206,407 & 60,661 & 17,998 & 6,085 & 15,122 & 15,171 & 15,162 & 15,206 & 43,795 & 14,809 & 2,057 \\
Copilot & 758,266   & 181,378 & 59,244 & 20,639 & 5,813 & 6,766  & 9,197  & 21,216 & 22,065 & 35,242 & 18,943 & 5,059 \\
Claude  & 693,698   & 103,572 & 59,928 & 18,970 & 5,807 & 4,390  & 5,438  & 24,371 & 25,729 & 36,593 & 18,020 & 5,315 \\
Cursor  & 201,428   & 57,855  & 36,873 & 11,218 & 4,290 & 587    & 1,127  & 19,053 & 16,106 & 28,957 & 7,033  & 883 \\
Jules   & 162,537   & 30,148  & 44,751 & 8,720  & 5,274 & 2,045  & 1,817  & 16,526 & 24,363 & 33,607 & 10,308 & 836 \\
Devin   & 46,292    & 6,778   & 8,654  & 1,652  & 4,477 & 269    & 325    & 3,092  & 4,968  & 6,127  & 1,396  & 1,131 \\
\midrule
\textbf{All Agents} & \textbf{4,371,890} & \textbf{558,777} & \textbf{270,111} & \textbf{76,807} & \textbf{31,746} & \textbf{29,179} & \textbf{33,075} & \textbf{99,420} & \textbf{108,437} & \textbf{184,321} & \textbf{70,509} & \textbf{15,281} \\
\textbf{Overall}    & \textbf{4,889,770} & \textbf{852,914} & \textbf{321,986} & \textbf{113,679} & \textbf{36,918} & \textbf{43,067} & \textbf{45,890} & \textbf{111,916} & \textbf{121,113} & \textbf{208,923} & \textbf{83,002} & \textbf{30,061} \\

\bottomrule
\end{tabular}

\vspace{3pt}
\begin{minipage}{0.98\textwidth}
\scriptsize
\end{minipage}
\footnotesize
\textit{Repository counts are deduplicated across cohorts and may not sum to totals. Rows and totals cover humans and the six analyzed agents only.}
\end{table*}

\subsection{Filtering, Sampling \& Enrichment}
\label{method:preprocessing-and-sampling}
After extraction, we filter candidate PRs and apply stratified sampling by programming language, creation date, and repository popularity to reduce bias from highly~\mbox{imbalanced subsets.}

\paragraph{Filtering}
\label{method:preprocessing:filtering}
Since we focus on integrated code changes, we restrict the analysis to merged PRs and exclude those without modified source files. The eligibility is then limited to PRs modifying source files in at least one of the four target languages: C++, Java, JavaScript, or Python, commonly used in agentic development \cite{popescu_2026_InvestigatingAutonomousAgent, aitw_2025_dashboard}. For multi-language PRs, we assign the dominant language based on changed-line volume in target-language files and restrict analysis to that language, excluding other files. We also exclude Python notebook files due to their non-conventional structure.

\paragraph{Sampling}
\label{method:preprocessing-sampling}
After filtering,~\bluex{we exclude CodeGen, Cosine, Junie, and OpenHands, 
which have fewer than 5,000 eligible PRs each (20,928 initial candidate PRs in total), 
leaving six agents for analysis (Table~\ref{tab:analyzed-dataset}).} We then sample approximately 50,000 PRs per cohort for merge-time analysis and approximately 5,000 PRs per cohort for post-merge longitudinal analysis, subject to the availability of eligible PRs.

The sampling is stratified along~\redx{the same} three dimensions: dominant language, PR creation time, and repository popularity. Language ensures coverage across target languages, while creation time is binned into hourly buckets to avoid over-representation from short activity spikes. Repository popularity is measured by GitHub stars and divided into low, medium, and high categories using quantile-based thresholds: low (0 stars), medium (1–18 stars), and high ($\geq$ 19 stars)~\cite{popescu_2026_InvestigatingAutonomousAgent}. Within each stratum, agent-authored and human-authored PRs are sampled in balanced proportions when sufficient eligible PRs are available; otherwise, all eligible PRs in that stratum~\mbox{are retained.} 

\paragraph{Enrichment}
We enhance each retained PR by cloning its base repository, linking extraction metadata to repository history, and resolving the base, head, and merge commits. The base commit defines the \textit{before} state, while the merge commit defines the integrated \textit{after} state. A snapshot denotes the PR source files from a commit after applying the dominant-language filter. We export the \textit{before} snapshot from the base commit and the \textit{after} snapshot from the post-PR reference. Similarly, we construct future snapshots for longitudinal analyses.

The resulting dataset comprises 270,111 agent-authored PRs and 51,875 human-authored PRs, as shown in Table~\ref{tab:analyzed-dataset}.

\subsection{Code Analysis}
\label{method:code-analysis}

We analyze each PR using its \textit{before}, \textit{after}, and, when available, future snapshots, extracting refactoring, code smells, and maintainability metrics. We use language-specific revision-differencing and static-analysis tools and normalize their outputs into common schemas, following established repository mining practice \cite{horikawa_2025_agenticrefactoringempiricalstudy, ottenhof_2026_HowAgentsRefactor, cynthia_2026_BugFixesEmpirical}. In cases of tool failures (e.g., malformed files or build issues), we mark PRs as ineligible for the affected metrics and manually verify \bluex{these} outputs.

\paragraph{RQ1. Refactoring}
\label{method:analysis:refactoring}
Refactoring detection compares pairs of code states, corresponding at merge time to the PR transition (\textit{before} → \textit{after}). We use RefactoringMiner~\cite{tsantalis_2022_refactoringminer2} for Java and Python, RefDiff~\cite{silva_2021_refdiff2} for JavaScript, and RefactoringMiner++~\cite{ritz_2025_refactoringminerpp} for C++\redx{, given their high accuracy and prior use on agent PRs~\cite{ottenhof_2026_HowAgentsRefactor, horikawa_2025_agenticrefactoringempiricalstudy}}. Detected operations are normalized and mapped to the Murphy-Hill taxonomy~\cite{murphy-hill_2012_HowWeRefactor}, distinguishing high-, medium-, and low-level changes.

\paragraph{RQ2. Code Smells and Maintainability}

Unlike refactoring detection, code smell and maintainability analyses are performed per snapshot. We detect smells using Designite \cite{sharma_2016_DesigniteSoftwareDesign, sharma_2024_designite2} for Java and Python\redx{, PMD~\cite{pmd_2026_PMD} for Java}, ESLint \cite{eslint_2026_ESLint} for JavaScript, and clang-tidy \cite{clang-tidy_2026_ClangTidy} with cppcheck \cite{cppcheck_2026_CppcheckToolStatic} for C++. Smells are normalized and mapped to the Mäntylä taxonomy \cite{mantyla_2003_TaxonomyInitialEmpirical}, grouping them into seven categories: bloaters, object-orientation abusers, change preventers, dispensables, encapsulators, couplers, and others. We also compute maintainability metrics capturing complexity, duplication, documentation, and composite maintainability. We provide a mapping of both taxonomies in our repository.

\paragraph{RQ3. PR and Repository Characterization}

For the subgroup analysis, PRs are characterized by dominant language, repository popularity, and domain. Each PR inherits a domain label from its base repository, representing the broader application context rather than individual changes. We consider five high-level groups\redx{, obtained by merging related GitHub topics (mapping in our package)}:~\emph{AI, Data, and Science}, \emph{Web and Mobile}, \emph{Backend, APIs, and Security}, \emph{Graphics}, and \emph{Distributed and Embedded Systems}. For domain inference, we follow an existing repository-topic classification approach~\cite{izadi_2021_TopicRecommendationSoftware}.
To account for newer GitHub topics, we retrain the TF-IDF one-vs-rest logistic regression classifier on 100,000 new repositories from 2024–2025, stratified by popularity and creation time. The model uses repository metadata, including names, descriptions, README files, wiki text, file paths, and GitHub topics. On a held-out test set, it achieves strong performance with S@1=0.73 and S@5=0.94. We retain predictions with confidence above 0.7 and map topics to domains using a predefined mapping. To validate this procedure, two authors independently annotated a random sample of 130 repositories, achieving substantial agreement (Cohen’s $\kappa = 0.79$), with disagreements resolved by a third author \redx{(85\% domain accuracy)}.

\paragraph{RQ4. Longitudinal Study}
\label{method:code-analysis:rq4}

For PRs included in the longitudinal analysis, we evaluate four post-merge time points ($+3$, $+7$, $+31$, and $+61$ days), building on prior short-term analyses while extending the observation window to capture longer-term maintainability evolution~\cite{popescu_2026_InvestigatingAutonomousAgent, molnar_2019_longitudinalevalofquality}. \redx{For each offset, we take the first default-branch commit after the target time and extract only the PR-touched dominant-language files; if no such commit exists, the snapshot is marked unavailable.} 
\redx{We then rerun smell and maintainability analyses and detect refactoring persistence on each future snapshot.}

\subsection{Evaluation Metrics}
\label{method:evaluation-metrics}

This section defines the PR-level metrics used throughout our study. All measurements are computed over dominant-language files. Let $p$ denote a PR, with \emph{before}, \emph{after}, and future snapshots denoted by $b$, $a$, and $s$, respectively, where $s\in\{\text{$+3$d},\text{$+7$d},\text{$+31$d},\text{$+61$d}\}$. A transition between snapshots $\ell$ and $\ell'$ is denoted by $\tau(\ell,\ell')$. Merge-time comparisons use $\tau_0=\tau(b,a)$, while longitudinal comparisons use $\tau_s=\tau(a,s)$.

\paragraph{ Refactoring Metrics}
\label{method:metrics:rq1}

$R_{p,\tau_0}$ denotes the refactoring operations set (RefOps) detected for PR $p$ during the merge-time transition $\tau_0$. We characterize refactoring along frequency, abstraction level, diversity, and code footprint dimensions.
Refactoring frequency is captured by RefCount ($|R_{p,\tau_0}|$) and RefOps/KLOC, which normalizes RefCount by 1,000 non-comment lines of code, while abstraction is characterized by the distribution of RefOps across Murphy–Hill levels.
Refactoring diversity (RefDiversity) uses Shannon entropy~\cite{shannon_1951_prediction}:
\[
\mathrm{RefDiversity}(p,\tau_0)=
-\sum_{t:q_t>0} q_t\log_2 q_t,
\]
where $q_t$ is the proportion of RefOps of type $t$.

Refactoring footprint is measured by added (\textit{RefAdded}) and removed (RefRemoved) lines associated with RefOps. Their sum defines RefLinesChanged, while LinesChanged/RefOp normalizes this quantity by $|R_{p,\tau_0}|$ for PRs containing at least one RefOp.

\paragraph{Code Smell and Maintainability Metrics}

$S_{p,\ell}$ denotes the set of smell findings for PR $p$ at snapshot $\ell$. We measure smell burden using SmellCount ($|S_{p,\ell}|$) and its normalized variant Smells/KLOC. We also report the distribution of smells across Mäntylä categories to capture smell profiles.

Structural maintainability is assessed using complementary metrics computed per snapshot and compared over $\tau_0$ and $\tau_s$. Cyclomatic Complexity (CC) captures control-flow complexity using McCabe’s formulation \cite{mccabe_1976_ComplexityMeasure}, while Halstead Volume (HV) reflects lexical complexity based on operators and operands \cite{halstead_1977_ElementsSoftwareScience}. We also report Comment Ratio (CR), \bluex{Duplicated} Lines Density (DLD), and Fan-out (FO) to capture documentation, line duplication, and outgoing dependency levels~\cite{sonar_2025_MetricDefinitionsSonarQube}. The Maintainability Index (MI) combines LOC, CC, HV, and CR under the Software Engineering Institute formulation of the Oman--Hagemeister model \cite{sei_2026_mi, oman_1992_MetricsAssessingSoftware, oman_1994_maintainabilityprediction}, where higher values correspond to higher maintainability. All metrics except DLD are computed using the MultiMetric library \cite{multimetric_2026_mm}.

\paragraph{Longitudinal Metrics}

PR-introduced RefOps in $\tau_0$ are tracked across future snapshots $s$. A RefOp is considered \emph{retained} if at least one associated code element remains identifiable in snapshot $s$.

Refactoring persistence is quantified using RefRetentionRate, defined as the fraction of original PR RefOps retained at snapshot $s$: 
\[
\mathrm{RefRetentionRate}(p,s)=
\frac{C^{\mathrm{ret}}_{p,s}}
{|R_{p,\tau_0}|},
\]
where $C^{\mathrm{ret}}_{p,s}$ denotes the number of retained RefOps at $s$. This metric is computed for PRs with at least one~\mbox{merge-time RefOp.}

Future code activity is captured using FTCommits, which counts the number of later commits that modify at least one PR-touched dominant-language file \bluex{since the previous snapshot}. For code smell and maintainability metrics $M$, we compute longitudinal change as: $\Delta M_{p,\tau_s}=M_{p,s}-M_{p,a}$.

\begin{figure}[!t]
    \centering
    \includegraphics[
        width=0.81\columnwidth,
        trim = 0 0 0 0,
        clip
    ]{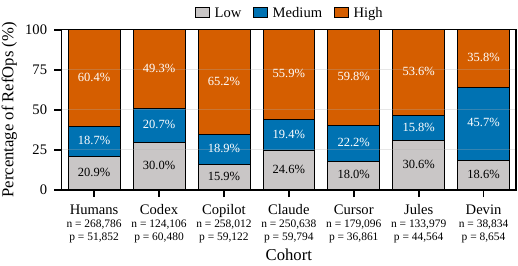}
    \caption{Distribution of RefOps across Murphy-Hill abstraction levels by cohort. Percentages are computed over RefOps within each cohort; $n$ denotes RefOps and $p$ denotes analyzed PRs.}
    \label{fig:rq1-murphy-hill-distribution}
\end{figure}

\section{Results}
\label{chapter:results}

\begin{figure*}[t]
    \centering
    \includegraphics[
        width=0.67\textwidth,
        trim = 0 0 0 0,
        clip
    ]{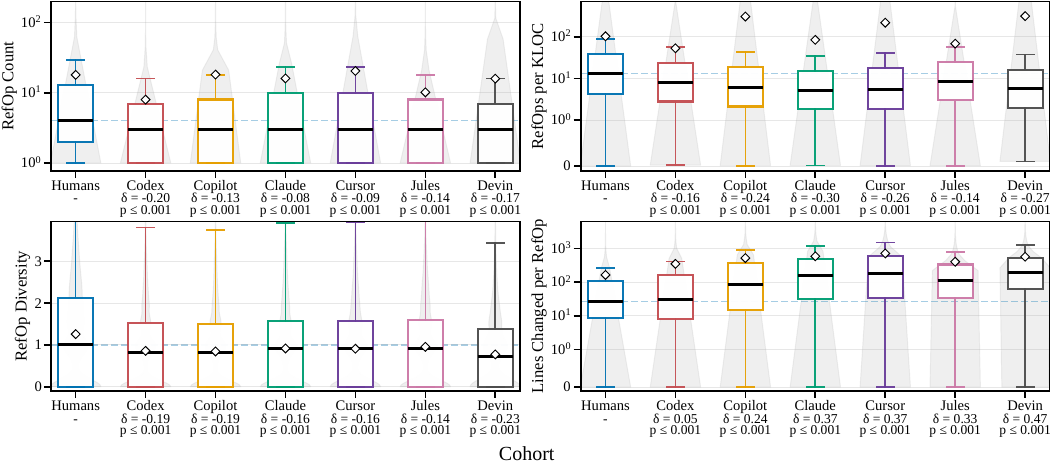}
    \caption{Comparison of refactoring scope and granularity metrics across cohorts. Dashed horizontal lines indicate the human median. For each ACA cohort, annotations report Cliff's $\delta$ effect size and whether the Benjamini--Hochberg-adjusted Mann--Whitney $U$ test satisfies $p \leq 0.001$ relative to the human baseline. For visualization purposes only, boxplots are clipped to the 1st--99th percentile to improve readability; all statistical analyses use the full data.}
    \label{fig:rq1-refactoring-metrics}
\end{figure*}

\subsection{RQ1: Refactoring Behavior}
\label{results:rq1}

\subsubsection{Refactoring Frequency}

Across 321,986 PRs, refactoring analysis succeeded for 321,327 (99.8\%). Within these, we detected 1,253,451 RefOps, including 984,665 in agent-authored PRs and 268,786 in human-authored PRs. Overall, approximately 26.5\% of PRs contain at least one RefOp. Refactoring is more frequent in human-authored PRs (28.9\%) than in agent-authored ones (25.9\%), with agent rates ranging from 23.8\% for Cursor to 29.7\% for Jules.

\subsubsection{Refactoring Type Distribution}

The most common RefOps differ across languages. In C++, both ACAs and humans focus on modifier-level changes, especially Add Parameter Modifier and Remove Parameter Modifier, although these are more prevalent in ACAs (28.1\%, 26.9\%) than in humans (17.8\%, 15.8\%). In Java, ACAs mainly perform Change Variable Type (7.5\%) and Move Class (5.5\%), while humans more often apply signature and type changes such as Add Parameter (5.6\%) and Change Variable Type (5.2\%). In JavaScript, both groups are dominated by movement operations, with ACAs more concentrated in Internal Move (49.1\%) than humans (32.2\%), who instead show a higher proportion of Move (25.6\%). In Python, ACAs most often perform Rename Variable and Add Parameter (11.8\%), while humans most frequently perform Add Parameter (10.9\%) and Modify Method Annotation (9.7\%). Among agents, Devin stands out for variable-level changes, with Replace Variable with Attribute accounting for 40.1\% in Python and Change Variable Type for 18.5\% in Java. Codex is strongly concentrated in C++ modifier-level changes, led by Add Parameter Modifier (33.2\%) and Remove Parameter Modifier (31.2\%).

\subsubsection{Refactoring Scope and Granularity}

Figure~\ref{fig:rq1-murphy-hill-distribution} shows that high-level RefOps account for the largest fraction in most cohorts. Human PRs are dominated by high-level changes with 60.4\%, while ACA patterns vary more across agents, ranging from 35.8\% for Devin to 65.2\% for Copilot. For medium-level changes, Devin is the main exception, with 45.7\%, whereas low-level changes are typically more frequent in Codex, Claude, and Jules than in humans. \bluex{Overall}, humans tend to perform more high-level refactorings, such as method extraction and class restructuring, than ACAs, with smaller differences at the medium level and similar \bluex{pooled} rates of low-level refactorings across both groups.

Furthermore, Figure~\ref{fig:rq1-refactoring-metrics} shows that human PRs have higher RefOps density and greater diversity than ACAs. Effect sizes indicate that Claude, Devin, and Cursor deviate most from human behavior~\bluex{in refactoring density}, while Jules is closest to humans. In contrast, ACA changes tend to affect larger code regions, particularly for Devin, Claude, Cursor, and Jules, whereas Codex remains close to humans. Most differences are statistically significant given the large sample size, with effect sizes \greenx{mostly} ranging from small to medium~\cite{romano_2006_appropriate_statistics}.

\begin{figure}[t]
    \centering
    \includegraphics[
        width=0.80\columnwidth,
        clip
    ]{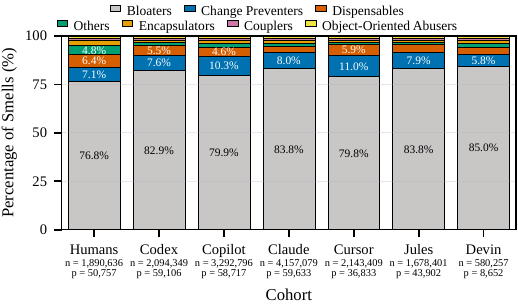}
    \caption{Distribution of smells across the Mäntylä taxonomy by cohort. Percentages are computed over detected smells within cohorts; $n$ denotes the number of smells and $p$ the number of PRs. Colored bars correspond to Mäntylä categories. For readability, values below 4.5\% are omitted.}
    \label{fig:rq2-mantyla-distribution}
\end{figure}

\rqanswer{RQ1}{
    \bluex{Most agents refactor less often than humans} and use less diverse RefOps. However, when ACAs do refactor, their RefOps tend to affect larger code regions, suggesting less frequent but broader refactoring activity. Refactoring patterns vary across agents: both groups are generally dominated by high-level RefOps, except for Devin, where medium-level changes are most common. Compared with most agents, humans perform a higher proportion of high-level RefOps.
    
}

\begin{figure*}[t]
    \centering
    \includegraphics[
        width=0.92\textwidth,
        clip
    ]{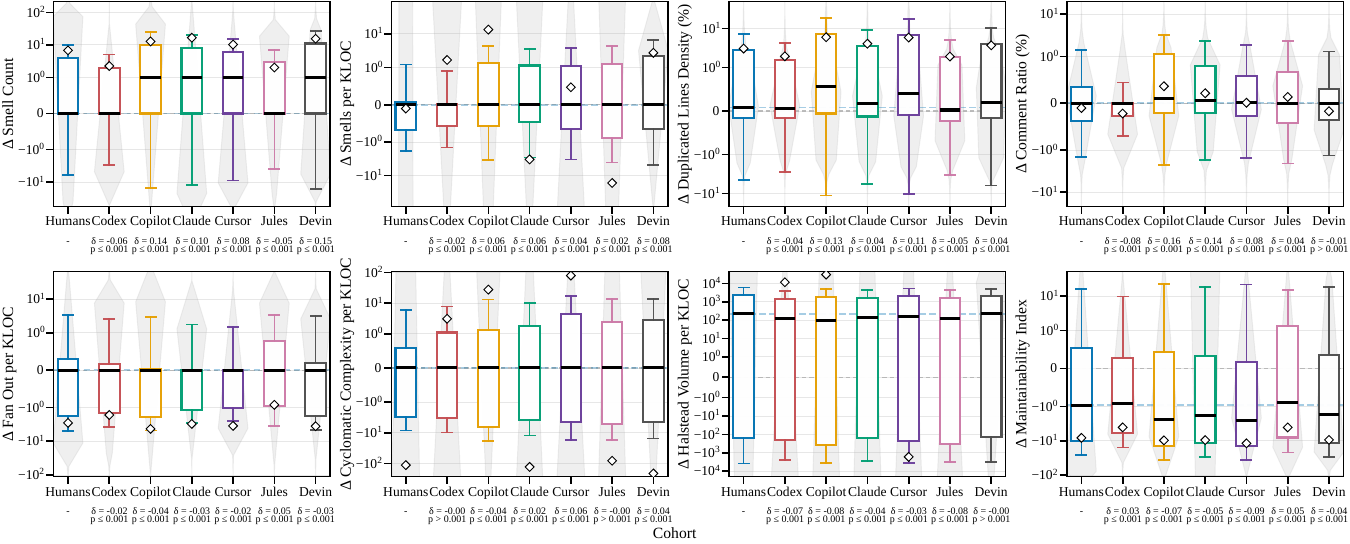}
    \caption{Comparison of code smell and maintainability metric changes across cohorts. For each ACA cohort, annotations report Cliff's $\delta$ effect size and whether the Benjamini--Hochberg-adjusted Mann--Whitney $U$ test satisfies $p \leq 0.001$ relative to the human baseline.}
    \label{fig:rq2-maintainability-smell-metrics}
\end{figure*}

\subsection{RQ2: Maintainability Outcomes}
\label{results:rq2}

\subsubsection{Code smells}

We detect 15,836,927 smells after successful tool execution on 317,600 eligible PRs (98.6\%). These include 13,946,291 in agent-authored PRs and 1,890,636 in human-authored PRs. In total, 76.7\% of agent-authored PRs contain at least one smell~\redx{ after merge, \bluex{including} pre-existing ones}, compared to 67.5\% for human PRs.

Figure~\ref{fig:rq2-mantyla-distribution} shows that smell composition is dominated by bloaters across all cohorts, accounting for 76.8\% of human and 79.8\%--85.0\% of ACA smells. Change preventers \bluex{are the second most common category (7.1\% for humans and 5.8\%--11.0\% for ACAs)}, while dispensables are comparatively rare. All remaining Mäntylä categories each account for less than 5\%, with \bluex{object-orientation} abusers being the least prevalent (1.4\% for humans and 0.3\%–0.7\% for ACAs), followed by couplers and encapsulators.

Moreover, Figure~\ref{fig:rq2-maintainability-smell-metrics} shows that median changes in code smell density are near zero across cohorts. Effect sizes relative to humans are~\redx{negligible}, ranging from Codex ($\delta=-0.02$) to Devin ($\delta=0.08$), with all $p\leq0.001$. Smell count changes follow a similar pattern, with several ACA cohorts showing higher increases in smells than humans (up to $\delta=0.15$), while Codex and Jules show slightly lower smell changes ($\delta\approx -0.05$). Thus, typical PRs indicate limited net density change, but certain agents exhibit higher smell-burden growth.

\subsubsection{Maintainability metrics}
 
We also compare merge-time changes through multiple maintainability metrics, as illustrated in Figure~\ref{fig:rq2-maintainability-smell-metrics}. Across these metrics, median changes are near zero except for HV, suggesting limited change for most PRs, with the majority of agent-human differences being statistically significant \bluex{given the large sample size}, although effect sizes remain~\redx{negligible to small} in magnitude.  

For DLD, agents tend to introduce more duplication than humans, most notably for Copilot ($\delta=0.13$) and Cursor ($\delta=0.11$), while Codex and Jules show slightly lower increases ($\delta\approx -0.04$). CR also varies by agent, with Copilot, Claude, Cursor, and Jules showing higher comment density, whereas \greenx{Codex shows slightly lower and Devin similar density}.

\greenx{FO} changes are~\redx{minimal} and usually lower for agents than humans, except for Jules, which shows a~\redx{marginal} increase ($\delta=0.05$). The complexity metrics show similar but not uniform patterns. For CC,~\redx{slight} positive changes can be seen for Cursor, Devin, and Claude ($\delta=0.02$–$0.06$), but \bluex{negative} for Copilot ($\delta=-0.04$), while Codex and Jules do not show noticeable differences. HV is consistently lower for ACAs with significant effects ($\delta=-0.03$ to $-0.08$), except Devin, which is similar to humans. MI change is near zero at the median, with~\redx{marginal} positive effects for Codex and Jules and~\redx{minor} negative shifts for Copilot, Claude, Cursor, and Devin. Collectively, ACAs show~\redx{negligible to} small but consistent effects across metrics, including lower fan-out and Halstead volume, agent-specific changes in smells and duplication, higher comment density for some agents, and more varied patterns in complexity and maintainability index. 
\begin{figure*}[t]
    \centering
    \includegraphics[
        width=0.77\textwidth,
        clip
    ]{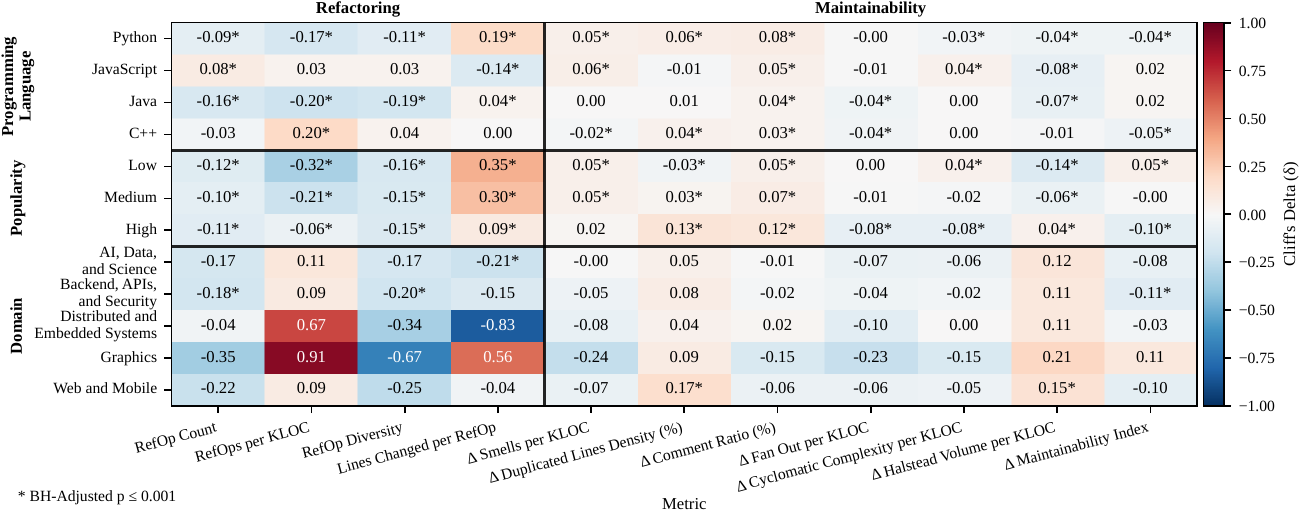}
    \caption{Effect sizes for ACA-authored PRs relative to the human baseline, stratified by programming language, repository popularity, and repository domain. Each cell compares ACAs against humans for the corresponding metric and stratum using a Mann--Whitney $U$ test with Benjamini--Hochberg correction; asterisks denote adjusted \redx{$p\leq0.001$}. Cell values report Cliff's $\delta$ effect size.}
    \label{fig:rq3-extended-effect-sizes}
\end{figure*}

\bluex{Finally, since cohorts differ in language and popularity mix}, we fitted generalized estimating equations clustered by repository and controlling for PR size, language, popularity, domain, creation month, and, for maintainability outcomes, the metric's before-snapshot value. All 13 pooled agent--human differences keep their direction, and all but DLD and MI remain significant~\mbox{(BH-adjusted $p \leq 0.001$).}

\rqanswer{RQ2}{
    Merged ACA-authored PRs are more likely to contain at least one code smell than human PRs, 
    but smell composition is similar across cohorts, with bloaters dominating both. Merge-time changes in maintainability metrics
    are typically modest at the median, with generally~\redx{negligible} ACA-human effect sizes. 
    Despite this, Copilot, Claude, and Cursor show higher smell counts, duplication density, and comment density, and lower fan-out and Halstead volume, while cyclomatic complexity and maintainability index show no consistent trend across agents.
    After adjustment, the duplication and maintainability index differences are no~\mbox{longer significant.}
}

\begin{figure*}[t]
    \centering
    \includegraphics[
        width=0.79\textwidth,
        clip
    ]{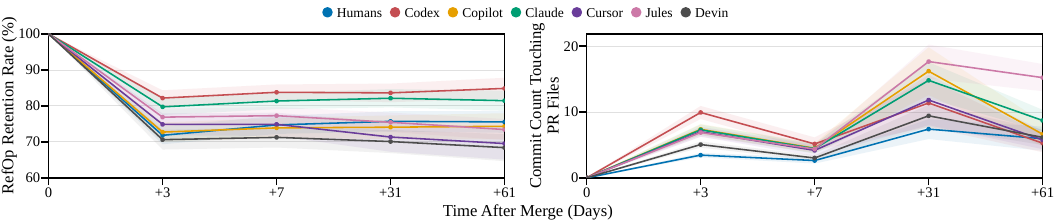}
    \caption{Longitudinal refactoring retention and future touching commits across cohorts. The $0$-day point denotes the after-merge snapshot. Later points denote the $+3$, $+7$, $+31$, and $+61$ day future snapshots. Lines show cohort means, and shaded regions denote 95\% confidence intervals.}
    \label{fig:rq4-refactoring-retention}
\end{figure*}

\begin{figure*}[t]
    \centering
    \includegraphics[
        width=0.9\textwidth,
        clip
    ]{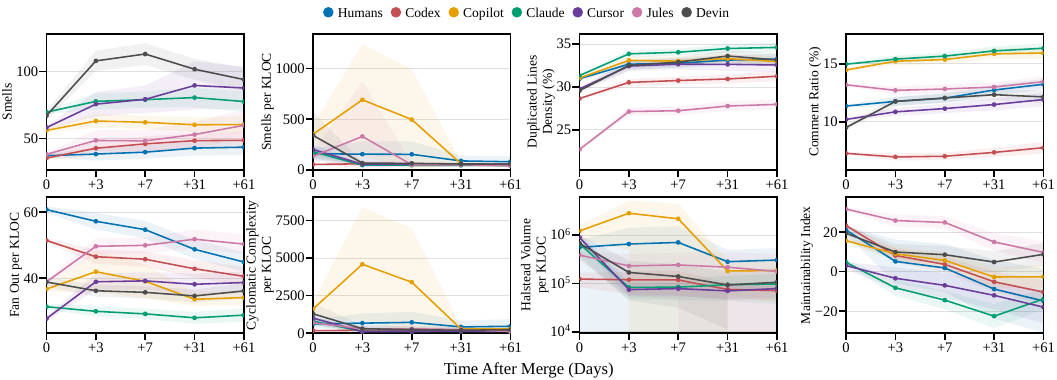}
    \caption{Longitudinal smell and maintainability trajectories across cohorts after merge. The $0$-day point denotes the after-merge snapshot; later points denote the $+3$, $+7$, $+31$, and $+61$ day future snapshots. Lines show cohort means, and shaded regions denote 95\% confidence intervals.}
    \label{fig:rq4-maintainability-evolution}
\end{figure*}

\subsection{RQ3: Influence of Repository Characteristics}
\label{results:rq3}

\subsubsection{Programming Language}
Figure~\ref{fig:rq3-extended-effect-sizes} reports ACA–human effect sizes stratified by programming language. Differences are most pronounced in Python and Java, where ACAs refactor less often and with lower diversity, but make larger changes when they do refactor. JavaScript shows a different profile, with slightly higher refactoring frequency but smaller changes per refactoring, while C++ stands out through increased refactoring intensity per KLOC, although effect sizes remain small~\redx{(up to $|\delta| = 0.20$)}.

Maintainability effects are also language-dependent but~\redx{mostly negligible}. The main differences can be seen in Python, where ACAs show higher smell, duplication, and comment-related changes, alongside lower complexity and Halstead volume, with fan-out largely unchanged. Similar but weaker patterns appear in JavaScript, Java, and C++. Across languages,~\redx{maintainability} effect sizes remain~\redx{minimal}, indicating limited practical differences.

\subsubsection{Repository Popularity}
Repository popularity shows a consistent pattern in refactoring behavior. Across low- and medium-popularity repositories, ACAs refactor less frequently and with lower diversity, but their refactorings tend to involve larger code changes per operation. The same direction holds in high-popularity repositories, \bluex{where these differences narrow but do not disappear}.

In terms of maintainability effects, the smell-related change is somewhat higher for ACAs in low- and medium-popularity repositories, while no clear difference appears in high-popularity projects. Duplication shows a tiny positive shift in most strata, except for a slight reduction in low-starred repositories ($\delta=-0.03$), while comment-related changes are consistently higher across all strata ($\delta=0.05$–$0.12$). Fan-out differences are mostly visible in high-popularity repositories, where ACAs make smaller changes ($\delta=-0.08$). Moreover, repository popularity is associated with decreasing CC and MI, but increasing HV, potentially reflecting higher underlying complexity in highly starred projects.

\subsubsection{Repository Domain}
Repository domain introduces additional variation in refactoring behavior. Backend, APIs, and Security \greenx{is the only domain with significantly lower refactoring activity and diversity} ($\delta=-0.18$ and $\delta=-0.20$). Distributed and Embedded Systems and Graphics exhibit the largest differences in refactoring frequency and lines changed per operation, although these differences are not statistically significant. AI, Data, and Science show a reduction only in change size per refactoring ($\delta=-0.21$), while Web and Mobile do not show clear differences.

Lastly, maintainability effects by domain are limited and concentrated in a few cases. Web and Mobile \bluex{show} higher DLD and HV changes ($\delta=0.17$ and $\delta=0.15$),~\redx{associated with} more complex and denser code changes under ACAs. Backend, APIs, and Security instead show a~\redx{minor} reduction in MI ($\delta=-0.11$), while the other metrics do not reveal consistent domain-level differences after correction.
\redx{Across domains, maintainability differences remain small.}

\rqanswer{RQ3}{
\redx{Repository characteristics are associated with ACA–human differences, but effects are context-dependent. Refactoring differences are clearest in Python and Java and in low- and medium-popularity repositories, where agents refactor less often and less diversely but affect larger code regions per RefOp. Maintainability directions remain relatively consistent across popularity strata, while domain effects are sparse and heterogeneous after correction, with the clearest signals in Backend, APIs, and Security.}
}

\subsection{RQ4: Longitudinal Post-Merge Evolution}
\label{results:rq4}

\subsubsection{Refactoring Retention}
Figure~\ref{fig:rq4-refactoring-retention} tracks the refactoring retention rate and subsequent activity around the affected code over time. As indicated, the retention rate drops after the merge and then stabilizes. After two months, human-authored PRs retain 76\% of RefOps, while ACA cohorts range from 68\% for Devin to 85\% for Codex. Mann--Whitney $U$ tests between agents and humans show a significant difference only after three days,~\redx{with a negligible effect size} (Cliff's $\delta=0.06$, $p \leq 0.001$), indicating similar retention between the two groups. 

In contrast, files modified by ACAs continue to receive more follow-up activity. Commit counts increase after merge, with a local maximum after one month, and remain above the human baseline \greenx{for most ACA cohorts} through 61 days, suggesting sustained post-merge attention to agent-edited code despite comparable RefOp retention over time.

\subsubsection{Maintainability Evolution}
In Figure~\ref{fig:rq4-maintainability-evolution}, we summarize the post-merge smell and maintainability trajectories. Code smells generally increase after a merge across cohorts, with agents typically staying above the human baseline. Devin shows the largest early rise, peaking after one week before declining by 61 days, while humans increase more gradually. Short-term volatility is higher for ACAs, with noticeable early spikes for most agents \bluex{and more early smell growth in agent-touched files}, but differences narrow after one month.

Maintainability trajectories show distinct but stabilizing patterns over time. DLD increases across all groups and stays high over the two months, while \bluex{CR remains stable}. FO shows divergent early behavior, with some ACAs increasing and others remaining flat or declining, but differences narrow as the human baseline also decreases. CC is more volatile within the first week, especially for Copilot\bluex{, whose spikes show wide intervals}, but differences shrink after 31 days. Similarly, HV fluctuates early before generally declining, indicating that lexical complexity does not consistently increase after merge. \greenx{MI declines for all cohorts, most steeply for humans, while Devin and Claude partly recover by 61 days.} 

In general, the~\redx{most visible} longitudinal~\redx{changes} appear in smell incidence, duplication, and complexity metrics. Rather than consistent degradation, ACA-authored contributions show higher short-term variability after the merge, with certain metrics stabilizing or converging over time.

\rqanswer{RQ4}{
\redx{ACA-authored RefOps are retained at rates comparable to human-authored RefOps~\bluex{overall, although rates vary across agents, and} 
agent-modified files receive more follow-up commits. Smells and duplication tend 
to increase after merge, while comment ratio, fan-out, complexity, and Halstead volume show 
no consistent direction and typically stabilize after early fluctuations.
\greenx{MI declines across cohorts, but not more steeply for ACAs than for humans.} 
Overall, agents do not exhibit consistent longitudinal degradation \greenx{relative to humans}, although Copilot and Jules show higher early post-merge volatility.}
}

\section{Discussion}
\label{chapter:discussion}

\bluex{Taken together, our findings suggest that agent-authored code is not consistently worse in measured quality, but still differs from human-authored code. Specifically, these differences concern refactoring behavior, smell prevalence, their dependence on repository context, and post-merge code evolution.}

\bluex{First, refactoring frequency alone does not capture how ACAs modify code. Compared to humans, agent-authored PRs contain fewer and less diverse refactorings, yet each refactoring tends to affect a larger code region, suggesting a sparser but coarser refactoring style. These findings extend prior evidence that ACA and human refactorings differ in type and granularity~\cite{horikawa_2025_agenticrefactoringempiricalstudy, ottenhof_2026_HowAgentsRefactor}.}
\bluex{Second, ACA refactoring goes beyond superficial edits, with both cohorts dominated by high-level Murphy-Hill refactorings. Humans perform these proportionally more often, although the difference varies~\mbox{by agent.}}

\bluex{Furthermore, median maintainability differences remain close to zero, and most ACA--human effects are negligible to small, indicating little impact for the average merged PR. However, \bluex{merged agent-authored PRs are more likely to contain code smells}, and some cohorts show increases in smells, duplication, and complexity over time, which may point to \bluex{risks tied to particular agents and changes rather than to agent authorship itself}.}
\bluex{Notably, MI does not reflect smells, duplication, or documentation density, and therefore should not be used alone to judge ACA code quality.}
\bluex{Repository characteristics also shape agent--human differences, most clearly in Python and Java and in low- and medium-popularity repositories. The popularity pattern aligns with observations of uneven ACA activity across OSS projects~\cite{popescu_2026_InvestigatingAutonomousAgent} and suggests that repository maturity and review capacity may shape~\mbox{agent outcomes.}}

Longitudinally, accepted agent RefOps show similar retention rates to human RefOps after the early post-merge period, \bluex{indicating that agent refactorings are not systematically discarded}. \bluex{However, ACA-modified files receive more follow-up commits, which may reflect integration or evolution rather than lower quality.}
\bluex{\bluex{Post-merge trajectories also} show early volatility but limited evidence of \greenx{agent-specific} longitudinal degradation, as some metrics fluctuate before stabilizing. \bluex{A possible explanation \bluex{is that agent changes are followed by a short burst of refinement after merge until they align with developer intent}, consistent with the high early churn reported in~\mbox{prior work~\cite{popescu_2026_InvestigatingAutonomousAgent}.}}}

\redx{More broadly, our findings carry several implications. For maintainers, refactoring count 
can understate the extent of agent changes, since \bluex{agents typically refactor} less often but over larger regions, 
particularly in low- and medium-popularity projects. Reviews \bluex{may therefore prioritize} refactoring scope, 
together with \bluex{smell changes}, and account for more follow-up commits on agent-touched files. 
For agent developers, the larger regions affected by agent refactorings motivate highlighting 
their scope and running static quality checks before opening a PR. For researchers, 
merged agent PRs still differ in code quality and post-merge activity, which a single score 
such as MI obscures, so agent evaluations should track multiple quality signals beyond the merge.}

\section{Threats to Validity}
\label{chapter:threats}

\paragraph*{Construct Validity}
ACA attribution is difficult to fully observe, as agents may contribute through 
untraceable workflows (e.g., CLI-based tools such as Claude Code or Codex), 
while developers may also omit disclosure of 
AI~\mbox{assistance~\cite{popescu_2026_InvestigatingAutonomousAgent}}\bluex{, which would likely bias differences toward zero}.
\redx{We therefore rely only on explicit, verifiable GitHub signals of ACA involvement.} 
In addition, refactoring and smell detection tools vary in precision, granularity, 
and language coverage. 
\redx{Since code elements that were reformatted or moved within a file may occasionally not match exactly, retention falls back to file persistence for such operations, applied consistently across cohorts.}
\bluex{Further, RefDiversity grows with RefOp count, so we interpret it alongside RefCount, and its difference persists after adjustment.}
The MI also provides limited interpretability due to its 
composite nature and fixed weights. We mitigate these limitations through complementary metrics, normalized categories, multiple-comparison correction, and manual validation of the data.

\paragraph*{Internal Validity}
For highly active ACAs, GitHub API results may be temporally concentrated, potentially under-representing broader agentic activity. 
PRs are also skewed toward low-star repositories, reflecting real-world OSS activity~\cite{popescu_2026_InvestigatingAutonomousAgent, aitw_2025_dashboard}. 
We mitigate these biases through stratified sampling across repository popularity and PR creation time periods. 
\redx{To study post-merge evolution, we deliberately restrict the analysis to merged PRs, so our findings characterize accepted contributions rather than all agent output.} \bluex{Moreover, since later snapshots require later commits, the set of PRs may differ across time points.}
\bluex{Lastly, although our adjusted analysis controls for PR and repository characteristics, our observational design captures associations rather than causal effects, since other factors such as task type may confound~\mbox{the comparison.}}

\paragraph*{External Validity}
Many ACA systems \redx{likely} evolved during the data-collection period, and their exact model or product versions are often not observable from GitHub metadata. We therefore focus on aggregate refactoring and maintainability patterns across large numbers of PRs rather than version-specific behavior, consistent with prior~\mbox{literature~\cite{popescu_2026_InvestigatingAutonomousAgent, li_2025_riseaiteammatessoftware}.}

\section{Conclusion}
\label{chapter:conclusion}

We introduced a new dataset of 4,910,698 PRs from ten agents and human developers across four programming languages. 
\redx{Using a stratified subset of 321,986 PRs} \bluex{from humans and six high-activity agents}, we analyzed how \bluex{they} differ in refactoring behavior and maintainability outcomes. 
Our findings show that \bluex{most agents} refactor less often but make more changes per refactoring, \bluex{while their PRs contain smells more frequently and differ little in maintainability metrics}. \redx{These refactoring differences are clearest in Python, Java, and low- and medium-popularity repositories, and after merge, agent refactorings are retained at rates similar to human ones, while agent-touched files receive more follow-up commits.}

What calls for attention in agent contributions is therefore not a generalized decline in code quality, but rather the extensive scope of their edits, the specific code smells they introduce, and the subsequent follow-up work they necessitate--nuances that single-score evaluations often obscure.

Future studies can build on this by extending the post-merge window, examining review dynamics, and analyzing task types to separate delegation effects from authorship.

\newpage
\bibliographystyle{IEEEtran}
\bibliography{report}

\end{document}